# Modelling the Observational Method Behind Ramesside Star Clocks: Contextualizing Relevant Factors

**J. Luna Zagorac and Sarah L. Symons**

**Abstract**. The Ramesside star clock is a presumed record of astronomical observations from ancient Egypt. The content of the star clock provides a dataset of observations, consisting of stars, dates, times, and star locations. However, the format does not directly describe the observational procedure used to create them. We propose an experimental approach whereby we can probe the procedure based on simulated observational models. The crux of this paper lies in the enumeration and discussion of observational factors that will significantly impact the results of our model. Roughly, these factors can be split into those for which we can make reasonable assumptions (motivated by the context and provenance of the clocks), those which we can test for, and ‘human’ factors which we cannot straightforwardly predict or assume. Crucially, we are not attempting star identification as a first priority, though it is a potential emergent property after complete analysis.

## Introduction

In the ancient Egyptian canon of astronomical textual sources, the Ramesside star clock is somewhat exceptional. It seemingly appears out of nowhere in the decorative program of royal tombs in the $20^{th}$ dynasty and disappears just as suddenly. In this paper, we focus on the observational method which could have produced the corpus, which we consider to be a necessary but missing component of situating the corpus in its proper historical context.

To begin addressing the observational method, this paper will first briefly contextualize the Ramesside star clock. Any investigation into the observational method must first consider the historical provenance of the text’s existing sources. In particular, the clock’s content will provide us with a dataset of observations, while its format will inform the kind of observational models we construct. We then discuss the challenges in modelling the observation method, before detailing twelve observational factors which will significantly impact the results of our model. Finally, we propose an experimental approach whereby we can probe the impact of a subset of these factors on our observational model.

## Background

The sources of the Ramesside star clock (RSC) are reproduced and described in Neugebauer and Parker’s *Egyptian Astronomical Texts Vol. 2* (hereafter *EAT2*).[1] We therefore limit this section to only the information most pertinent to our investigation and refer interested readers to *EAT2* for details.

**Sources.** The painted texts and diagrams that compose the RSC are found in three pharaonic tombs in the Valley of the Kings: those of Ramesses V/VI (tomb KV9), Ramesses VII (KV1), and Ramesses IX (KV6).[2] The tomb of Ramesses VIII has not been located, so a slim hope for a further copy exists.[3] The earliest of these tombs was begun c. 1150 BCE, while the latest was sealed no later than 1100 BCE, giving us a narrow timeframe for the existing sources.

Additionally, a fragment of papyrus Turin Cat. 2038 contains draft designs for two tombs, including an early version of the design for KV2 featuring an RSC.[4] This pushes the latest date of existence to the second year of the reign of Ramesses IV (when the tomb was begun), approximately 1164 BCE to 1154 BCE.[5] Though it contains no additional astronomical information, Cat. 2038 shows that the RSC existed on papyrus. This supports the idea of the text being copied from a single original document, bolstered by the general consistency of the four surviving copies. Beyond this, there are no hints in the archaeological or literary record about the development of the RSC or its uses outside royal tomb decoration.

[1] Otto Neugebauer and Richard A. Parker, *Egyptian Astronomical Texts Vol. 2* (Providence, RI: Brown University Press, 1964).

[2] Neugebauer and Parker, *EAT2* (1964).

[3] Edwin C. Brock, ‘The Clearance of the Tomb of Ramesses VII’, in *Valley of the Sun Kings: New Explorations in the Tombs of the Pharaohs: Papers from the University of Arizona International Conference on the Valley of the Kings*, ed. by Richard H. Wilkinson (Tucson, AZ: University of Arizona Egyptian Expedition, 1995), pp. 47–67 (p. 13).

[4] Nicholas Robert Brown, ‘The Falcon Has Flown: Funerary Rituals as Performance, Power Display, and Transformation During the Royal Funeral in New Kingdom Egypt (circa 1550-1070BC)’ (unpublished PhD, University of California, 2024), pp. 349–50; Sara Demichelis, ‘Le projet initial de la tombe de Ramses IV?’, *Zeitschrift für ägyptische Sprache und Altertumskunde*, 131 (2004), pp. 114–33 Pls. XIV-XVI.

[5] Donald B. Redford, *Pharaonic King-Lists, Annals, and Day-Books: A Contribution to the Study of the Egyptian Sense of History*, SSEA Publication (Mississauga: Benben, 1986); Jürgen von Beckerath, *Chronologie des ägyptischen Neuen Reiches* (Hildesheim: Gerstenberg, 1994).

**Context**. The RSC is painted on plaster ceilings in the three royal tombs (Figure 1). It is placed in association with other astronomical content and fits into the decorative program of other astronomical diagrams, such as those of Senenmut, Seti I, or the Ramesseum.[6] It always appears with a back-to-back pair of astronomical diagrams, running as a band or third register beneath the top register (southern stars) and middle register (northern stars) in place of the optional third register material, the lunar months (c.f. the Ramesseum ceiling or the Karnak water clock).[7] It therefore takes the place of a *calendrical element* rather than being associated with the northern or southern part of the sky-diagram.

Papyrus Turin Cat. 2038 serves to contextualise the RSC in the repertoire of programmatic decoration in XXth dynasty tombs. The location of the planned star clock in Cat. 2038 was eventually occupied by the vignette from the *Fundamentals of the Course of the Stars* and the *Book of the Night*—two texts characterized by the enclosing figure of the sky-goddess Nut, back-to-back.[8] No other connection between the RSC and the *Fundamentals* is known.

We cannot know why the planned RSC was replaced with the *Fundamentals*—just that both existed within the vocabulary of tomb decoration at the time and were considered suitable for a pharaoh’s burial chamber, with the final choice being the *Fundamentals*.[9] Both the *Fundamentals* and the RSC are highly time-and-date-dependent texts and thus very detailed ‘moving’ representations of the sky. Before this dynasty, the more static astronomical diagrams (termed ‘astronomical representations’) were apparently sufficient to represent the sky, being ordered diagram of the various stars and planets.[10]

Another type of depiction of the night sky throughout the year dates back to the early Middle Kingdom, as evidenced by from coffin lids from the Asyut Necropolis with the ‘diagonal star tables’ on the inside of their lids.[11] The only

---

[6] Otto Neugebauer and Richard A. Parker, *Egyptian Astronomical Texts Vol. 3* (Providence: Brown University Press, 1969).

[7] Symons, ‘Classification of Ancient Egyptian Astronomical “Diagrams”’; Neugebauer and Parker *EAT3* (1969) Monument 3.

[8] Demichelis, ‘Le projet initial de la tombe de Ramses IV?’

[9] von Lieven, *The Carlsberg Papyri 8: Grundriss des Laufes der Sterne. Das sogenannte Nutbuch*.

[10] Sarah L. Symons, ‘Classification of Ancient Egyptian Astronomical “Diagrams”’, *Journal for the History of Astronomy*, 46.1 (2015), pp. 66–75; Neugebauer and Parker *EAT3* (1969) includes New Kingdom examples Monuments 2, 3, 6-11, 13-18, 21-24, and 26-30.

[11] Sarah L. Symons, ‘Contexts and Elements of Decanal Star Lists in Ancient Egypt’, in

one of these coffins owned by a royal person was that of a queen of Mentuhotep II, *ꜥꜣšyt* ‘Aashayit’.[12] These diagonal star tables bear some parallels with Ramesside star tables, but also some major differences, which we will highlight and discuss where appropriate.

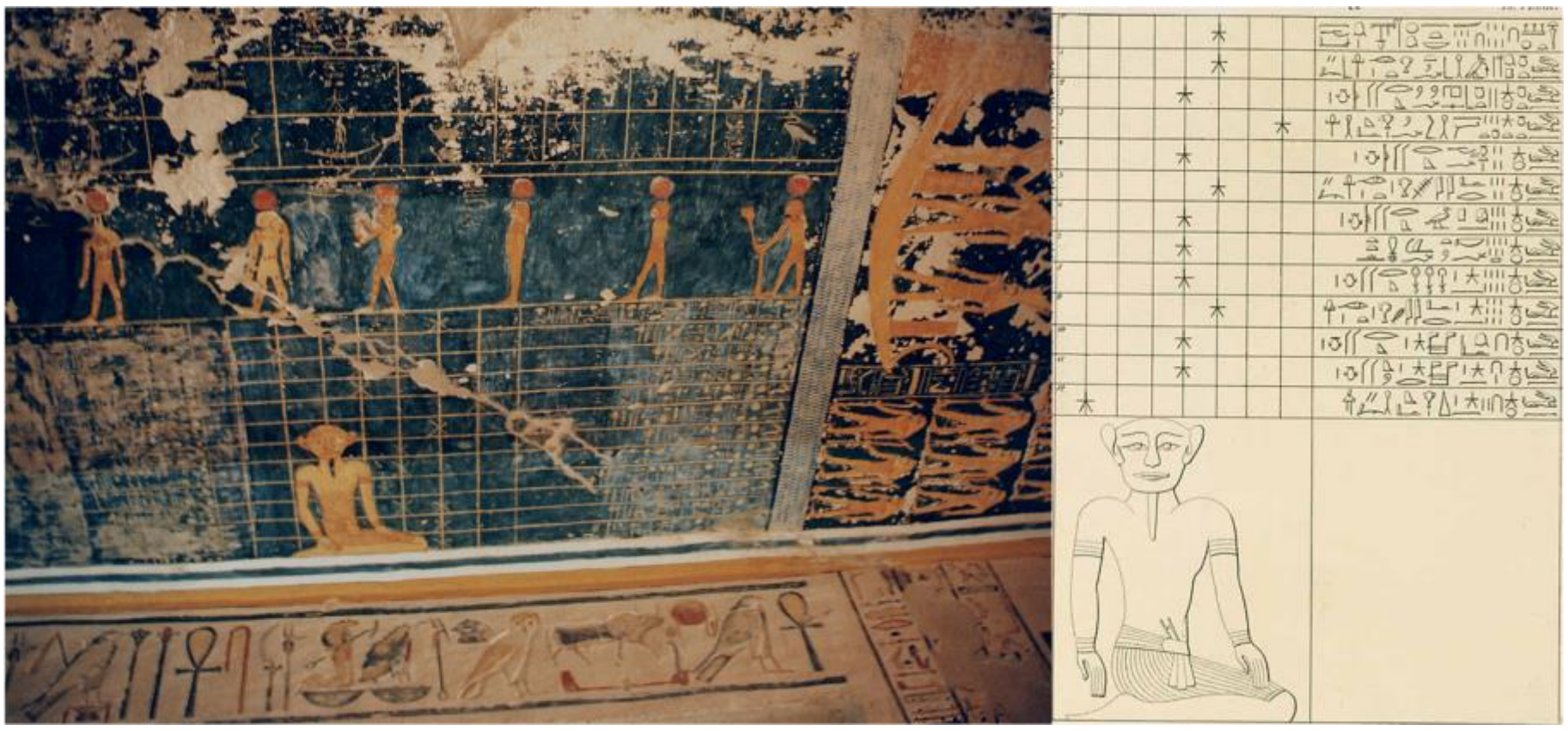

***Fig. 1: Left***: *A photograph of an RSC table from the tomb of Ramesses IX (KV6). The layout of this particular table is likely the consequence of limited space: the figure is inserted into the grid (rather than sitting just below it), and there are only 12 rows. Consequently, the third row from the bottom erroneously contains two stars marking two different positions, and the star in the fourth row from the bottom lies between two lines. All 7 vertical lines denoting the possible star positions are present, and all but -2 are populated with at least one star. To the right of the grid, the positions, hours, and star names are also indicated in the text. (Photo: S. Symons)*

***Right***: *A detail from a drawing of an RSC table from the tomb of Ramesses V/VI (KV9). The seated figure is depicted below the star grid which is made up of the usual 13 rows and 7 significant vertical lines. The accompanying hieroglyphic text indicates star names and their*

---

*Traditions of Written Knowledge in Ancient Egypt and Mesopotamia*, ed. by Daliah Bawanypeck and Annette Imhausen, Alter Orient Und Altes Testament, 403 (Münster: Ugarit-Verlag, 2015), pp. 91–122; Marcel Zitman, *The Necropolis of Assiut: A Case Study of Local Egyptian Funerary Culture from the Old Kingdom to the End of the Middle Kingdom*, Orientalia Lovaniensia Analecta, 180, (Leuven: Peeters, 2010).

[12] Otto Neugebauer and Richard A. Parker, *Egyptian Astronomical Texts Vol. 1* (Providence, RI: Brown University Press, 1960) Coffin 1.

*positions, also illustrated with one star in each row. (Drawing by Richard Lepsius, part of Pl. 22 in Denkmäler aus Ägypten und Äthiopien Vol. III).*

**Description**. While each RSC source has some areas of damage, the existence of four copies and the formulaic structure allow the entirety of the document to be restored.[13] The full RSC contains 24 tables, each showing a grid of 13 rows of stars placed on one of seven significant vertical lines (Figure 2). Next to the grid are 13 rows of text, and below it (when space allows) is a seated male figure, his head turned *en face* towards the viewer. Such a depiction is unusual but by no means unique.[14]

The first row (indexed as Row 0) of text contains the date—one of 24 half months of the Egyptian Civil Year—and states “the beginning of the night”; subsequent rows state instead “the end of the $n^{th}$ hour”, where n runs from 1 to 12. The 24 tables therefore cover almost a full year, with no mention of epagomenal days. Additionally, each row names a star and its position, with the same position (discounting copying errors) shown on one of the seven vertical lines. The position is indicated relative to the body of the seated figure, and can be central (indexed as 0), above either eye (±1), either ear (±2), or either shoulder (±3). The left side of the figure we refer to with negative numbers and is labelled “right” or “west” in the text; the right side is labelled “left” or “east.”

**Content**. The names of the 47 stars used in the RSC form a set unique to this context (**Figure 3**), with only a few known from other contexts. Neugebauer and Parker named the set “hour stars” and grouped them into constellations. Each star was then assigned a letter indicating its constellation plus a sequential number within that constellation. Crucially, the hour stars are distinct from the decans of the diagonal star tables: the former are stars of the half-month, while the latter are stars of the 10-day ‘week’. Decans also continue to exist outside the diagonal star tables, while the hour stars are never again mentioned in surviving texts.

Each row of a single table names a different, single hour star; each column, however, may have two or more stars in the same table occupying a given position. A star appearing in one position in one table is not necessarily recorded as being in the same position in subsequent tables. The position is not, therefore, an intrinsic characteristic of the star (e.g. its declination), but an observational characteristic which changes from day to day. The use of different positions also suggests the hour stars were indeed individual stars.

[13] Neugebauer and Parker, *EAT2* (1964).

[14] Youri Volokhine, *La frontalité dans l’iconographie de l’Egypte ancienne*, Cahiers de la Société d’égyptologie (Genève: Société d’égyptologie, 2000).

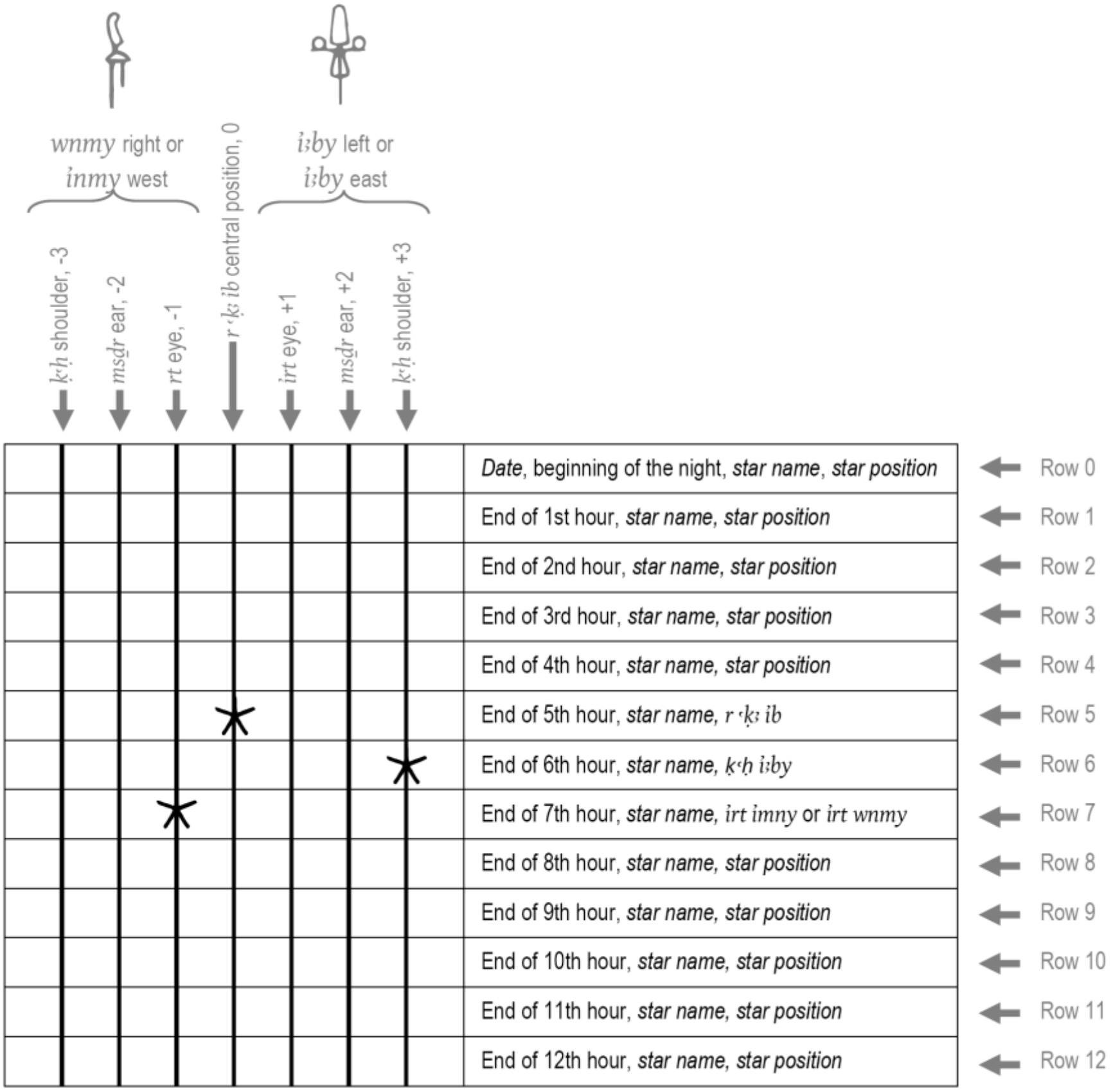

***Fig. 2:*** *The schematic layout of one table (of twenty-four) in a Ramesside star clock. On the right, thirteen rows of text, varying only in the details in italics. On the left, a grid populated by thirteen stars, one per row. Each star is placed on one of seven positions, indicated by the heavy vertical lines. The names given to these positions are explained above in grey. The grid position and the position given in the text matches, absent copying errors, as exemplified in rows 5, 6, and 7. (Diagram by S. Symons.)*

| | | |
|---|---|---|
| **Giant** | E1 | *tpy-ꜥ šwty nt nḫt* |
| | E2 | *šwty nt nḫt* |
| | E3 | *tpy-ꜥ ḥḏ=f* |
| | E4 | *tp nḫt* |
| | E5 | *tp (n) ḥḏ nt nḫt* |
| | E6 | *ḥḏ nt nḫt* |
| | E7 | *nḥbt nḫt* |
| | E8 | *ẖꜣb=f* |
| | E9 | *mndt=f* |
| | E10 | *bgs nḫt* |
| | E11 | *sḏḥ=f* |
| | E12 | *pd nḫt* |
| | E13 | *sbḳ=f* |
| | E14 | *pt=f* |
| | E15 | *ỉy sꜣ pt=f* |
| | E16 | *sbꜣ n sꜣ pt* |
| | F | *ꜣryt* |
| **Bird** | G1 | *bꜣnt nt ꜣpd* |
| | G2 | *tp n ꜣpd* |
| | G3 | *ḥtyt nt ꜣpd* |
| | G4 | *kft=f* |
| | H | *sbꜣ n ḫꜣw* |
| | J | *sbꜣ n sꜣr* |
| **Orion** | K1 | *tpy-a (sbꜣ n) sꜣḥ* |
| | K2 | *sbꜣ n sꜣḥ* |
| **Sothis** | L1 | *sbꜣ n spdt* |
| | L2 | *ỉy ḥr-sꜣ (sbꜣ n) spdt* |
| **Two Stars** | M1 | *tpy-ꜣ sbꜣwy* |
| | M2 | *sbꜣwy* |
| | N | *sbꜣw nw mw* |
| **Lion** | O1 | *tp n mꜣỉ* |
| | O2 | *sd n mꜣỉ* |
| | P | *sbꜣw ꜣšꜣw* |
| **Mooring Posts** | Q1 | *(tpy-ꜣ) mnỉt* |
| | Q2 | *ṯꜣ nfr* |
| | Q3 | *šmsw (n) ḥꜣt (n) mnỉt* |
| | Q4 | *mnỉt* |
| | Q5 | *šmsw n mnỉt* |
| | Q6 | *šmsw ỉy ḥr-sꜣ mnỉt* |
| **Hippo** | R1 | *rdwy (n) rrt* |
| | R2 | *pd n rrt* |
| | R3 | *ḥry-ỉb n mnty=s* |
| | R4 | *bꜣḥ n rrt* |
| | R5 | *ḫpd n rrt* |
| | R6 | *mndt n rrt* |
| | R7 | *ns=s* |
| | R8 | *šwty n rrt* |

***Fig. 3:*** *The Ramesside star clock hour stars. EAT2 grouped them into constellations E-R (omitting I) from the content of their names. Constellations F, H, J, N, and P have only one hour star member. The other constellations’ hour stars are numbered in EAT2 in approximate sky-order by their behaviour in the tables, although stars which appear only one or two times cannot be sequenced confidently. Constellations F, H, K, and M are reminiscent of decanal names while O, Q, and R are similar to ‘circumpolar’ constellations. Table after EAT2. (Diagram by S. Symons.)*

## Star clock modelling and its challenges

The content of the star clock presented above comprises a dataset of star positions at regular times throughout the year. Along with its form, this seems to suggest that the RSC contains either a record of observations or is itself a tool based on a series of observations. Either case implies an observational practice via an unknown technique. The only direct evidence of this technique is the vocabulary used in the text, the depiction of the human figure, and the stars paced within a time-space grid.

This evidence has its limitations, including damage and loss in the KV copies; errors made while recording and re-copying the material; the use of many otherwise unknown stars; and our lack of a concrete date or location for creation. We do not know which area of the sky the observations were taken in, nor the meaning of the six positions surrounding the central *r ꜥḳꜣ □b* location. There are also more nuanced difficulties: we do not know what the limitations, selection process, and levels of diligence were in the original observations. For example, why one star would be chosen over another if two were available, what happened if there was no bright star in the right place at the right time, whether certain stars were preferred or omitted for symbolic or other cultural reasons, etc.

The most prominent model for the observations thus far is that of Neugebauer and Parker. It involves a pair of exactly north (observer) and south (target figure) astronomers recording meridian transits, an assumption made on page 1 of *EAT2* with no discussion at all. Though entirely sensible, their meridian model leaves many questions about observational procedure unanswered, as do subsequent attempts at star identification.[15] Indeed, systematically modelling and testing the observational technique is not a simple task; a complete model must consider many interacting factors, ideally in a format that produces falsifiable consequences for each stated assumption and tunable parameter.

For this reason, we will enumerate and discuss twelve relevant observational factors in the following section. Where pertinent, we will also discuss their relevance to the Neugebauer and Parker model.

## Discussion of observational factors and assumptions

**Factor 1: Date of data collection.** The original series of observations must predate the first appearance of the RSC, giving us latest date of 1150 BCE. It is not possible to state definitively what the earliest or ‘real’ date of the observations was, but we have two potential pointers:

1) the behaviour of the stars in the tables;
2) the levels of interest in astronomy in the surrounding culture.

[15] Juan Antonio Belmonte, ‘The Ramesside Star Clocks and the Ancient Egyptian Constellations’, *Uppsala Astronomical Observatory Reports*, 59 (2003), pp. 57–65; Christian Leitz, *Altaegyptische Sternuhren* (Leuven: Peeters, 1995).

If we knew exactly how the tables had been observed, we could use the behaviour of Sirius at the ‘beginning of the night’ and/or the end of the twelfth hour to date the observations. Our lack of knowledge about the observational method, however, makes this a circular argument.

Secondly, we can speculate that the RSC was developed at a time when interest in astronomy at the highest social level was elevated. One era in particular presents itself: the re-coincidence of *prt-spdt*, the annual heliacal rise of Sirius and beginning of the Civil Year. The Osireion, with its focus on the original moment *zp tpy*, describes this moment in the centre of the vignette of the *Fundamentals*. Text T2 states “The act in the first month of Akhet when Sopdet rises”.[16] Strictly speaking, *prt spdt* and I Akhet 1 only coincide once every 1461 Civil Years.

One such ‘moment’ occurred around 1300 BCE.[17] It is therefore tempting to suggest a narrative that during the post-Amarna period which led to the immensely successful pharaohs of the XIXth dynasty (Seti I and onwards) would have been seen as a time of reestablishing *Maat*, with the sky returning to the ideal state as it was at the time of origin, *zp tpy*. The Osireion itself could be seen as a physical representation of this, with key religious and astronomical texts being gathered to decorate it.[18] The already-extant *Fundamentals* and pre-Middle Kingdom Diagonal Star Table are present; however, the RSC is not.[19] Could it instead have emerged directly from this period of astronomical interest? The *Fundamentals* has been described as a textbook, with its students being priests.[20] Could they have used the *Fundamentals* and diagonal star tables as the basis for new observations, which then became the RSC? This is speculative, but not an impossible narrative.

Therefore, it is reasonable to begin our model tests by setting a date of 1300 BCE as an origin date for the RSC. Fortunately, the change in star positions due to precession over the course of a few hundred years is minor for naked-eye astronomy. Dates much earlier than 1600 BCE would, however, require further testing.

---

[16] Neugebauer and Parker, *EAT1* (1960) Pl. 47.

[17] Neugebauer and Parker, *EAT1* (1960).

[18] Henri Frankfort, *The Cenotaph of Seti I at Abydos* (London: Egypt Exploration Society, 1933); Margaret A. Murray, *The Osireion at Abydos* (London: B. Quaritch, 1904).

[19] Neugebauer and Parker, *EAT1* (1960).

[20] von Lieven, *The Carlsberg Papyri 8: Grundriss des Laufes der Sterne. Das sogenannte Nutbuch*.

**Factor 2: Place of observation (latitude).** We have no reason to look anywhere but Thebes (latitude 25.7°N), where all the tombs containing the RSC are. In contrast, most diagonal star tables are found in Asyut, pointing to a location of observation for them some 170 km north of Thebes at latitude 27.2°N. In both cases, there is no real reason why the location of observation must be coincident with the event location of their use as decoration, but we do not have evidence for any other point of origin, or any evidence against them being local. Furthermore, Egypt was essentially a long, narrow country at this period, spanning at least 10° of latitude, with Thebes being approximately central. Thus, even if the observations were conducted much further north or south, choosing Luxor as a location for our model also gives the smallest possible error.

**Factor 3: Situation of observation (locale and horizon).** We have no direct information about where observations may have been conducted in the New Kingdom. We may guess from the context of finds like the Karnak water clock and by the titles of certain types of priests that timekeeping and astronomical duties were a priestly occupation and that a temple could be a likely locale. From later temples such as that at Dendera, which has astronomical decoration in its roof chapels, we can even go so far as to guess that a temple roof would provide an excellent viewing platform with mostly clear horizons all around. Far earlier, observers or sentries (possibly astronomical) are associated with a *tp ḥwt*, ‘terrace’ or ‘roof’ in Abusir in the Old Kingdom, further supporting temple rooftops as sites of observation.[21]

**Factor 4: time of starting and ending observations.** The beginning and end of observations on any night are naturally limited by star visibility. Times of darkness also depend on direction of observing; at the beginning of the night the eastern horizon darkens first, while the western horizon is darker near dawn than the east. Given its low latitude, however, the period of twilight in Egypt is relatively short. A smaller effect is also caused by the azimuth of sun rise and set changing throughout the year. For the sake of simplicity, we have chosen to use the modern definition of astronomical twilight (when the Sun’s altitude reaches -18°) as a starting point.

[21] Juan Antonio Belmonte and José Lull, *Astronomy of Ancient Egypt: A Cultural Perspective*, Historical & Cultural Astronomy (Cham: Springer International Publishing, 2023).

**Factor 5: timing the hours.** Although there is some evidence from New Kingdom sun dials to suggest that day hours were not strictly of equal length throughout the day, the surviving New Kingdom water clock shows that night hours were more-or-less even in each month of the year (reproduced experimentally).[22] As expected, the hours are shorter near the summer solstice and longer at the winter solstice. However, the hours told by the RSC cannot be described simply as seasonal sunset-sunrise hours, because the twilight period between the sun setting and the stars appearing is not covered by the star clock. The hours of the day are therefore not instantaneously followed by the hours of the night. Consequently, on average across the year, each night hour would be shorter than 60 minutes. We therefore fit 12 time periods in between the time of the beginning of the night and the end of the twelfth hour, knowing that these periods will be always shorter than classical seasonal hours would be at the same time of year.

**Factor 6: direction of observation.** The grid of stars is shown either directly over the head of the seated figure or surrounding it. This close relationship suggested to Neugebauer and Parker that the observational method must be based on an observer looking at a seated figure and relating the positions of stars to that figure. As noted above, in *EAT2* they do not enter any discussion about possible directions of this primary observational orientation. They simply state that the observations were taken on or near to the north-south meridian, meaning that the ‘target figure’ would be sitting due south of the observer: precisely, repeatedly, due south.

From the point of view of modern positional astronomy, this makes perfect sense. The north horizon point, north celestial pole, zenith, and south horizon point all lie on a great semicircle, defining along its length the culmination of every visible star’s arc. All objects cross this meridian travel perpendicularly east to west in the best possible observing conditions: through the thinnest atmosphere and far away from horizon and disturbed air. Furthermore, meridian transits can directly produce equal hours. In sum, Neugebauer and Parker’s remains the consensus opinion and, indeed, the most likely scenario for an observational star

[22] B. Cotterell, F. P. Dickson, and J. Kamminga, ‘Ancient Egyptian Water-Clocks: A Reappraisal’, *Journal of Archaeological Science*, 13 (1986), pp. 31–50 (p. 49); Allan A. Mills and Sarah L. Symons, ‘The Karnak Clepsydra: An Ancient Scientific Instrument’, *Bulletin of the Scientific Instrument Society*, 66 (2000), pp. 18–20.

clock.

However, discussion of practical feasibility of this system has been somewhat lacking (completely so in *EAT2*), and the meridian idea has not been thoroughly tested or even explored. For one, there is no indication that equal hours were used to tell time in New Kingdom Egypt. Fixed lengths of time did exist and were used for day/night-length ratios, as exemplified by the 19th dynasty Cairo Calendar.[23] However, while these fixed lengths of time might measure a time period (doing something ‘in one hour’), that’s not the same as measuring the ongoing time of day (doing something ‘at one o’clock’). Thus, the Cairo Calendar table implies the existence of a *timer*, rather than a *clock* with equal hours. Furthermore, sundials and water clocks strongly indicate that seasonal hours were used both before and after the RSC. Therefore, the feature of meridian observations that modern astronomers find naturally attractive cannot be assumed to be equally beneficial to ancient eyes.

The transit star clock model also does not consider what we know about Egyptian culture and practice of the time. For example, although cardinal directions existed in Egypt, no concept of “a north-south meridian” as we now understand it (an imaginary line in the sky), or the benefits of such a construct have survived in texts or other practices.

Furthermore, the RSC itself is the only instance of anything resembling a sky ‘coordinate’ system from the civilisation. Even land-based coordinates are not attested, although surveying and measurement are. How “due south” was determined and maintained is unknown in detail, but it was possible for fixed structures, which do not require an instantaneous method of alignment and can be set up after a period of observation lasting many hours or, indeed, many nights. A fixed alignment, therefore, suggests that the RSC could only be used in a place that had due south marked permanently—not unreasonable if the temple roof locale is likely. On the other hand, if a marker *were* placed, there is no reason for why it must point precisely due south at all: the important point was reproducibility rather than precise cardinal alignment. The alignment of the temple itself, or the Nile, or a horizon feature, or even a pylon, statue, or obelisk could all have been more obvious directional systems to use.

In summary, although a due-south direction of observation makes intellectual sense from a modern astronomical perspective, we do not know this for certain, and any serious investigation must consider the weakness of the evidence for strict north-south alignment (Figure 4).

[23] A. M. Bakir, *The Cairo Calendar No. 86637* (Cairo: Antiquities Department of Egypt, 1966); Christian Leitz, *Tagewählerei: das Buch ḥ3t nḥḥ pḥ.wy ḏt und verwandte Texte* (Otto Harrassowitz Verlag, 1994).

**Factor 7: positions.** In addition to the primary central direction, the star grid also shows three positions to each side. In the grids, stars are not shown in square gaps between vertical position lines but centred on the lines themselves, suggesting some degree of precision. However, in the real sky, stars are very small bright points sparsely sprinkled in dark space; therefore, our model must be able to include a star that is ‘near enough’ to a measuring position to be acceptable for use. It also must decide whether there is a ‘gap’ between measuring positions, where a star is too far along from one measuring point but not yet closest to the next. We therefore introduce the concept of bins and gaps, the width of which can be adjusted from a continuum with no gaps through to a rigorous system of stars having to be almost exactly in the right place to count (Figure 5). The model can show the conditions under which realistic star density means not enough stars fall into measurement bins to produce a complete set of tables.

Furthermore, the RSC grids depict seven equally spaced positions; however, it must be noted that Egyptian drawing style did not use scale and these positions could have had accelerating spacing in either direction, even asymmetrically. For a clear example, compare the markings on L-shaped sundials ÄM 19743 and 19744 in Berlin and in the Osireion diagram.[24] The Egyptian practice at the time was to draw relative positions but to specify dimensions via text labels (see papyrus Turin Cat. 2038 mentioned above and its more famous relative Cat. 1885). In other words, the concept of ‘scale drawings’ is not present even in architectural practice. However, drawing human figures using a grid system to establish bodily proportions was common practice.[25] Given the RSC star position labels reference specific features of the characteristic seated figure, Bernadette Brady has suggested utilizing the appropriate bodily proportions as one ansatz for accelerating star position spacing worth testing.

The nature of these positions has not been thoroughly explored, and no parallels or prototypes of such a system have been suggested. Thus, our model allows for bins and gaps to be arranged in equal or accelerating/decelerating spacing. In the original tables no star appears in two consecutive hours, suggesting that the positions do not overlap from one hour to the next. This limits the overall extent of the set of positions to being a space of sky shorter than that which can be traversed by one star in one ‘hour’.

---

[24] Frankfort, *Cenotaph* Pl. LXXXIII.

[25] Gay Robins. *Proportion and Style in Ancient Egyptian Art*, Chapter 5. (Austin: University of Texas Press, 1994).

**Factor 8: altitude.** If two people are opposite one another, at equal eyeline height, whether standing or kneeling, the shoulder, ear, and eye will appear close to the horizon. Stars at that altitude are the hardest to observe as they may not have emerged from horizon features or penetrated the thicker atmosphere through which the observer is looking. If we relax our view to looking ‘somewhat above the target’s head’—how much is ‘somewhat’? Are all the stars used at the same altitude, or will any do as long as they are in the right direction? Star and constellation names suggest that the range of altitude of observation should be investigated along with direction and bin/gap sizes rather than assumed. We can model this by applying different sizes of observational windows (Figure 4).

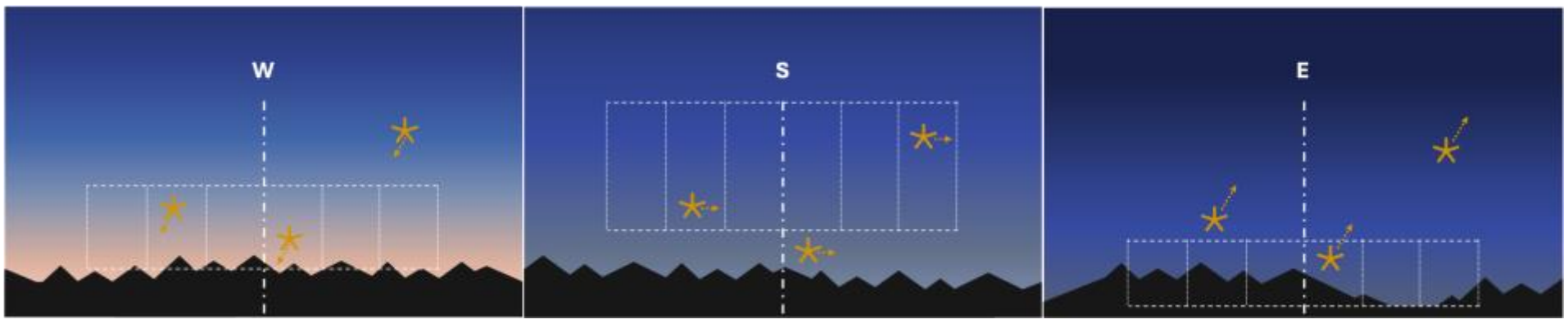

**Fig. 4:** *Illustration of possible observational models for **Factor 6**, the direction of observation, and **Factor 8**, the altitude window, shown here at a moment shortly after sunset. The leftmost image illustrates observing westward: the stars are setting and the sky is still fairly light. The centre image illustrates observing southward, where the stars are transiting. The rightmost image illustrates observing eastward, where the stars are rising and the sky is darkest. Each case has a different range of altitude window, thus selecting different subsets of the three stars. (Diagram by L. Zagorac.)*

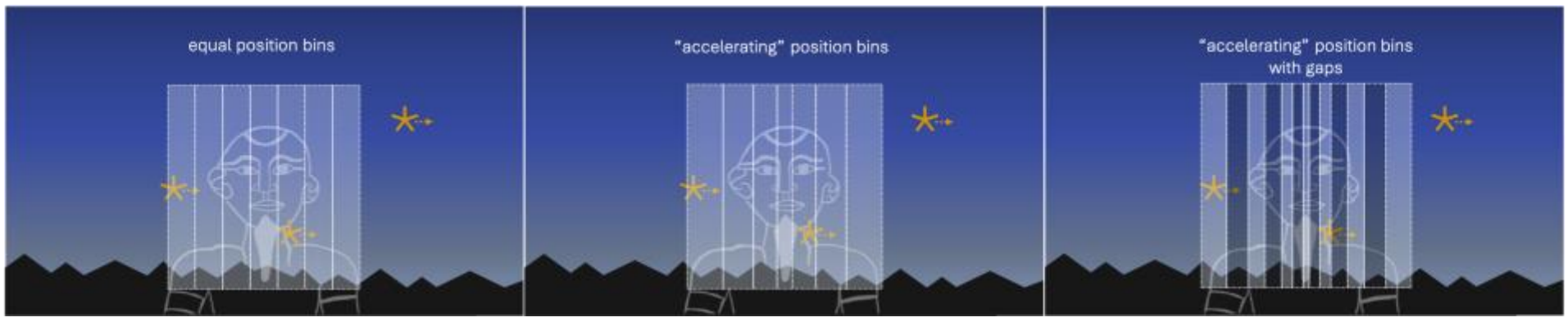

**Fig. 5**: *Each position must have some range in azimuth, or bin size (**Factor 7**). These may be equally sized (left panel) or “accelerating,” for example by getting wider away from the*

*center position (middle panel). In either case there may also be gaps between the position bins (rightmost panel, illustrated with the darker strips) where observations are not conducted. (Diagram by L. Zagorac.)*

**Factor 9: star names.** As discussed above, the hour stars used in these tables are distinct from the much more frequently encountered decans. The latter include Sirius, stars in the region of Orion, the Pleiades (most likely), and are generally characterised by a similarity to Sirius (*Fundamentals*). No such definition, no matter how vague, exists for the hour stars.

However, a few of the hour stars seem to be related to decans. For example, there is a decan called *spdt* and an hour star *sbꜣ n spdt* ‘star of Sopdet’. The phrase ‘*sbꜣ n* ___’, ‘star of ___’, is not used in decan lists but is common in hour stars. This phrasing and the depiction of single stars on the grid suggest that the RSC had moved away from using asterisms and instead used single stars. This notion of decans being more asterism-like is reinforced in the depiction of decans in astronomical representations of the New Kingdom and onward, where decans are assigned numbers of stars.[26]

Furthermore, some hour star names strongly suggest that the RSC included stars from constellations depicted in the northern circumpolar group. This group consists of several figures that are habitually depicted in astronomical representations and elsewhere as being distinct from the decans. A common explanation is that these are the stars which do not rise and set: the Immortal or Imperishable Stars first mentioned in the Old Kingdom Pyramid Texts.[27] However, it has also been suggested that the constellations relate to the circumpolar area without falling entirely within it.[28]

Having both decans and ‘northern’ star names in a single group presents difficulties for any observational hypothesis for the RSC. Neugebauer and Parker suggested that there were duplicate names in the sky: a ‘northern lion’ (as depicted in the astronomical representations) and a ‘southern lion’ only attested in the hour stars. Indeed, we have many duplicate names in our own constellations: two lions, two dogs, two bears, etc. We note, however, that the northern names occur in one region of the hour star list and the most obvious southern (decan-like) names in an opposite region, suggesting otherwise.

[26] Neugebauer and Parker, *EAT3* (1969) p.105 ff.

[27] James P. Allen, *The Ancient Egyptian Pyramid Texts*, 2nd Ed. (Atlanta: SBL Press, 2015).

[28] Rolf Krauss, *Astronomische Konzepte und Jenseitsvorstellungen in den Pyramiden texten*, p. 86 ff. (Wiesbaden: Harrassowitz, 1997).

**Factor 10: physical human and equipment factors.** Eyesight and stature could affect observation results, as could the reliability of any equipment such as timers employed in the activity.

**Factor 11: human psychological and cultural factors.** Traits and behaviours such as consistency, adherence to instructions, understanding of procedures, punctuality, personal diligence and integrity, continuity of personnel, and interpretations of cultural significance (for example, do observers have favourite or ‘(un)lucky’ stars that they try hard to include or avoid?) all affect observing records. We cannot know whether records and copies were made and kept carefully and consistently, nor whether the observations were checked and refined after being made.

**Factor 12: overall intent.** Contributing to Factor 11, and indeed the plan behind the observational program writ large, are many questions about the intention behind the document we now see reproduced in the Ramesside tombs. Were the tables made as a single series of observations, a once-and-for-all record of the way the stars moved? Were they part of an ongoing program of regular observations, performed year-after-year as a duty or ritual? Were they the results of a series of observations designed to act as a back-up for if the sky was not visible? Were they designed to result in a time-telling clock? Though arguably the most foundational, questions of intent are unfortunately least likely to be answered by modelling or indeed at all, barring discovery of new archaeological evidence.

## Experimental Approach

What is available now that was not available to Neugebauer and Parker in the 1960s is the ability to digitally model the ancient Egyptian sky quickly and accurately, enabling us to investigate the effect of various ideas, assumptions, and methodologies of observation. We are therefore presented with an interesting opportunity: we have a dataset of observations and an observed sky which we can model with confidence. The missing component is the method by which the dataset was generated from the source system: the observational technique.

Adding the preceding list of factors to the observational record (the RSC) and our ability to realistically model the observed system (the ancient Egyptian night sky), we can now attempt to reverse-engineer the method from the data. Given the sheer number of factors, we begin by making motivated initial assumptions for a subset of factors and hold them fixed:

1. Date: 1300 BCE
2. Place: Luxor
3. Horizon: we assume a clean horizon for observations
4. Start and end of the night: astronomical twilight
5. ‘Hours’: equal divisions of time between end and beginning of twilight.

Note that we can easily relax these assumptions in the future. Our key variables are Factors 6, 7, and 8, and so our model permits multiple runs encompassing a wide parameter space for directions, bins, gaps, and altitudes.

Factor 9 is novel to our model. Rather than attempting a one-to-one mapping between star names as we know them today and the listed hour stars, we will instead endeavour to match the features of the amalgamated data over 24 tables statistically. We propose to do this by creating “synthetic” RSCs for a range of parameter values for our variables (Factors 6-8), then compare the statistical properties of the synthetic and real data sets to reject or refine our given model. In approaching the problem this way, we are relying not on one given assumption (e.g., that ‘*sbꜣ n spdt*’ must be Sirius), but on the properties of the *entire* dataset.

Finally, there are human factors which a computational model cannot help us fully investigate, 10, 11, and 12. Even though we have not encoded these in our model, we note them here as a reminder of the additional elements behind the choices made by the original observers made. We assume ‘good’ horizons and diligent, consistent observers.

While we cannot differentiate between the myriad human factors with our observational model, we can attempt to aggregate their effects. We propose to do so by examining a randomly generated artificial sky in addition to the physical sky as it appeared above ancient Egypt. The key is ensuring that the statistics of the random sky (e.g. the number of visible stars and distribution of their brightnesses) match the physical sky. By making synthetic observations of both these skies with the same model and contrasting the results, we can attempt to differentiate between properties which can be accounted for by the underlying statistics of the night sky and those which *cannot*. In the latter case, it becomes highly likely that the selection process involved some more ‘human’ element.

Each run of the model simulates and records a complete set of observations for one year. The results are formatted to match the real RSC, producing 24 tables of 13 rows each. For each set of observational parameters, we therefore have three tables of results to compare:

1. The real, original Ramesside star clock;
2. The model’s results of applying the observational parameters to the

simulated sky, using real stars;

3. The model’s results of applying the observational parameters to a generated sky, using stars that follow realistic distribution of magnitude, but which are randomly placed.

We will present the results of these experiments in a forthcoming publication.

## Acknowledgements

We would like to thank the undergraduate students who contributed to the data behind this project: Sydney Deslippe, Marian Farra, and Jonah Walker. LZ acknowledges support from a Trottier Space Institute Fellowship at McGill. Research at Perimeter Institute is supported in part by the Government of Canada through the Department of Innovation, Science and Economic Development Canada and by the Province of Ontario through the Ministry of Colleges and Universities.